\documentclass[aps, prl, twocolumn, superscriptaddress, nofootinbib, floatfix, noshowpacs]{revtex4-2}
\pdfoutput=1
\newif\ifcomment
\usepackage{amsmath,amssymb}
\usepackage{color,url}
\usepackage{listings}
\usepackage{slashed}
\usepackage[pdftex]{graphicx}
\usepackage{epstopdf}
\usepackage{epsfig}
\usepackage{grffile}
\usepackage{relsize}
\usepackage{float}
\graphicspath{{./img/}}
\usepackage{soul}

\usepackage{CJKutf8}

\usepackage[mathscr,scaled=1.15]{urwchancal}
\DeclareFontFamily{OT1}{pzc}{}
\DeclareFontShape{OT1}{pzc}{m}{it}%
{<-> s * [1.15] pzcmi7t}{}
\DeclareMathAlphabet{\mathpzc}{OT1}{pzc}{m}{it}

\definecolor{purple}{rgb}{0.5,0,0.5}
\definecolor{blue}{rgb}{0.0,0,0.9}
\definecolor{prdblue}{rgb}{0.133,0.118,0.498}
\usepackage[colorlinks=true, pdfstartview=FitV, linkcolor=prdblue, citecolor= prdblue, urlcolor=prdblue]{hyperref}

\RequirePackage{comment}

\begin{document}
\begin{CJK*}{UTF8}{gbsn}

\title{$\,$\\[-6ex]\hspace*{\fill}{\normalsize{\sf\emph{Preprint no}.\ NJU-INP 127-26}}\\[1ex]
Timelike Pion and Kaon Form Factors and Quark-Hadron Duality}

\author{Daniele Binosi%
    $^{\href{https://orcid.org/0000-0003-1742-4689}{\textcolor[rgb]{0.00,1.00,0.00}{\sf ID}}\,}$}
\affiliation{European Centre for Theoretical Studies in Nuclear Physics
            and Related Areas  (\href{https://ror.org/01gzye136}{ECT*})\\ Villa Tambosi, Strada delle Tabarelle 286, I-38123 Villazzano (TN), Italy}

\author{Craig D. Roberts%
	$^{\href{https://orcid.org/0000-0002-2937-1361}{\textcolor[rgb]{0.00,1.00,0.00}{\sf ID}}\,}$}
\affiliation{School of Physics, \href{https://ror.org/01rxvg760}{Nanjing University}, Nanjing, Jiangsu 210093, China}
\affiliation{Institute for Nonperturbative Physics, \href{https://ror.org/01rxvg760}{Nanjing University}, Nanjing, Jiangsu 210093, China}

\date{
2026 November 28. 
}

\begin{abstract}
\vspace*{-3ex}

\hspace*{7em}Email: 
\href{mailto:binosi@ectstar.eu}{binosi@ectstar.eu} (DB);
\href{mailto:cdroberts@nju.edu.cn}{cdroberts@nju.edu.cn} (CDR)
\\[1ex]
An approach is proposed that enables timelike pion and kaon elastic electromagnetic form factors to be deduced from limited information on their spacelike behaviour. 
It is illustrated using form factor results at spacelike momenta obtained using continuum Schwinger function methods, wherewith the new approach delivers timelike predictions that both cover the entire domain that has thus far been experimentally explored and compare favourably with available data.  
The analysis suggests that quark-hadron duality is a quantitative reality for practically all timelike momenta.
\end{abstract}

\maketitle
\end{CJK*}

\noindent\textit{1.\ Introduction}\,---\,%
Pions ($\pi$) and kaons ($K$) are Nature's most fundamental Nambu-Goldstone bosons.
They are massless in the absence of Higgs boson couplings into QCD and their properties are salient expressions of emergent features of strong interaction dynamics. 
Nevertheless, in being seeded by only one valence quark and one valence antiquark, they are -- from some perspectives -- the simplest systems in the catalogue of complex bound states whose structure is supposed to be described by quantum chromodynamics (QCD), the strong interaction component of the Standard Model of particle physics.  

Restoring Higgs couplings, kaons are distinguished from pions by the fact that, in addition to a single light valence quark/antiquark, \textit{i.e}., up, $u$, or down, $d$, they contain a valence strange quark/antiquark ($s$/$\bar s$), \emph{e.g}., $K^+ = u \bar s$.
Pions contain only light valence degrees of freedom, \emph{e.g}., $\pi^+ = u\bar d$.
So, comparisons between $K$ and $\pi$ properties are a direct measure of quark flavour symmetry, SU$(3)$, breaking induced by the Higgs boson. 
At the Lagrangian level, SU$(3)$-flavour is broken on a huge scale: the ratio of quark current masses is $\hat m_s/[(\hat m_u + \hat m_d)/2] \approx 27$ \cite{ParticleDataGroup:2026mpi}.  
Yet in most measurable properties, like $K$ and $\pi$ leptonic decays, the differences between them are merely $\sim 20$\% effects.  
Plainly, strong interaction dynamics work to very effectively dampen Higgs-induced quark current-mass impacts.


Signals for $\pi$, $K$ compositeness were obtained above forty years ago 
in measurements that are sensitive to the single form (structure) factor, $F_{\mathsf P}$, that characterises scattering of a charged lepton from a pseudoscalar meson \cite{Ackermann:1977rp, Brauel:1979zk, Amendolia:1984nz, Amendolia:1986wj, Dally:1980dj, Amendolia:1986ui}.
By scattering energetic mesons from atomic electrons, Refs.\,\cite{Amendolia:1984nz, Amendolia:1986wj, Dally:1980dj, Amendolia:1986ui} delivered  $\pi^-$, $K^-$ electromagnetic charge radii \cite{Cui:2021aee}.  
This method provides direct access to their structure, but data can only be obtained at spacelike squared momentum transfer $Q^2 \lesssim 0.2\,$GeV$^2$.
%
%
(The light-quark $\pi^0$ is its own antiparticle, so, $F_{\pi^0}(Q^2) \equiv 0$, but for the neutral kaons, $F_{K^0}(Q^2) = -F_{\bar K^0}((Q^2)) \not\equiv 0$.)

The dependence of $F_{\mathsf P}$ on $Q^2$ provides the cleanest available window onto how QCD builds these Nambu-Goldstone bosons from quarks and gluons.  
Recognising this, many subsequent experiments have been performed and proposed, with the aim of increasing $Q^2>0$ and so probing deeper into the QCD structure of these systems; \emph{e.g}., Refs.\,\cite{Horn:2007ug, Blok:2008jy, Horn:2006tm, Huber:2008id, Carmignotto:2018uqj, E12-19-006, Ketzer:2026ytc, Arrington:2021biu, Lu:2025bnm}.  
Such experiments typically use lepton scattering from a baryon's meson cloud (Sullivan process \cite{Sullivan:1971kd}); hence, careful benchmarking is required in order to extract reliable form factor information.
This is under control in extant analyses \cite{Horn:2016rip, Qin:2017lcd, Perry:2018kok}, but may present a challenge at future facilities \cite{Arrington:2021biu, Lu:2025bnm}. 


Spacelike $Q^2$ has been the focus because exact QCD predictions and numerous phenomenological and theoretical calculations are available on this domain; \emph{e.g}., Refs.\,\cite{Lepage:1979zb, Efremov:1979qk, Lepage:1980fj, Chung:1988mu, Cardarelli:1995dc, Braun:1999uj, Maris:2000sk, Bakulev:2004cu, Brodsky:2007hb, Chang:2013nia, Yao:2024drm, Alexandrou:2021ztx, Ding:2024lfj, QCDSF:2025giv}.  
Robust predictions on $s=-Q^2 >0$ are far more challenging because hadron resonance (excited state) contributions dominate the timelike behaviour of elastic form factors at intermediate $s$ values; and, hitherto, no theoretical approach has been capable of delivering objective predictions on $s \gtrsim m_\rho^2$, where $m_\rho \approx 0.77\,$GeV is the mass of the first resonance (the $\rho$-meson) that appears above the $\pi^+ \pi^-$ production threshold.

Notwithstanding, it is expected that the perturbative QCD (pQCD) $|F_{\mathsf P}|$ prediction \cite{Lepage:1979zb, Efremov:1979qk, Lepage:1980fj} will be valid at both deep spacelike and timelike momenta.
Confirming this and, indeed, interest in the resonance region itself as a tool for studying QCD dynamics, have motivated many $e^+ e^- \to {\mathsf P}^+ {\mathsf P}^-$ experiments; \emph{e.g}., 
Refs.\,\cite{CLEO:2005tiu, BaBar:2012bdw, BESIII:2015equ, 
Seth:2013eaa, BaBar:2014uwz, BaBar:2015lgl, CMD-3:2016nhy, Kozyrev:2017agm, BESIII:2018ldc, BESIII:2021yam, BESIII:2023zsk}.
Large $s$ is more readily achievable using such processes; so, pQCD might more rapidly be tested.
Moreover, ahead of spacelike measurements, the mid-$s$ region is already charted. 


These latter two features of timelike form factors are relevant to another aspect of strong interaction phenomena, \emph{viz}.\ quark-hadron duality \cite{Bloom:1970xb, Poggio:1975af, Shifman:2000jv, Melnitchouk:2005zr}, 
the idea that the highly structured profile displayed by form factors at values of $s$ in the resonance region
should be recovered ``in average'' if one uses quark+gluon degrees of freedom to complete the calculation.  
The questions are: is this true; if so, at what $s$-value does the duality domain begin? 

We introduce an approach that delivers objective predictions for the timelike behaviour of $\pi^\pm$, $K^\pm$, $K^0, \bar K^0$  electromagnetic form factors using results for these form factors that are only available on a limited spacelike-$Q^2$ domain.
The scheme exploits the Schlessinger point method (SPM) and the analysis shows that quark hadron duality is realized for practically all timelike momenta.  

\medskip

\noindent\textit{2.\ SPM and Benchmark}\,---\,%
The SPM was introduced sixty years ago \cite{Schlessinger:1966zz, PhysRev.167.1411}.
Built upon interpolation via continued fractions, it is a tool for extrapolation of analytic functions.
The SPM avoids assumptions about the function used to represent the source information and incorporates and expresses both local and global features of that source.  
This last property underpins the reliability of subsequent extrapolations.  

The SPM is capable of reconstituting an analytic function within a radius of convergence fixed by that one of the function's branch points which lies nearest the real domain from which the sample points are drawn. 
Today's SPM implementations include a statistical element; so, reconstrucations of an unknown underlying curve come with a  quantitative estimate of uncertainty.

The SPM is free from bias: it is blind to prejudice concerning the target function; hence, delivers objective estimates of the analytic continuation of the function being sought.
%
The SPM has been blind-tested against many models and validated in applications that include
determination of hadron and light nucleus radii from electron scattering \cite{Cui:2022fyr};
extraction of resonance properties from scattering data \cite{Binosi:2022ydc};
and
prediction of hadron electromagnetic and gravitational form factors \cite{Yao:2024drm, Yao:2024uej, Yao:2024ixu, Cheng:2024cxk}.


\begin{figure}[t]
\centerline{%
\includegraphics[clip, width=0.45\textwidth]{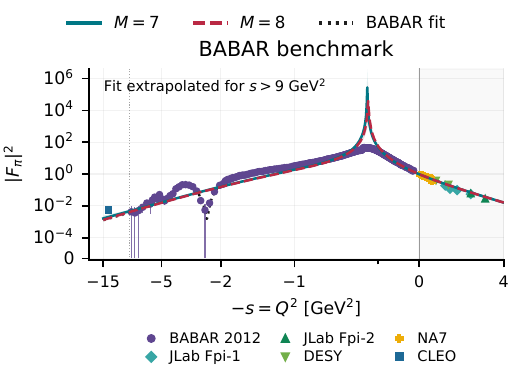}}
\vspace*{-2ex}

\caption{\label{F1source}
Pion elastic timelike \cite{Pedlar:2005sj, BaBar:2012bdw} and spacelike \cite{Amendolia:1986wj, Ackermann:1977rp, Brauel:1979zk, Horn:2006tm, Huber:2008id} 
form factor data along with a phenomenological fit \cite[BaBar]{BaBar:2012bdw}: this fit is the dotted black curve.
$M=7$ SPM result -- solid dark-cyan curve;
$M=8$ SPM -- dashed red.
Both are bracketed by the associated 68\% band defined in Eq.\,\eqref{eq:babar-spm-summary}.
}
\end{figure}

The SPM is best elucidated by illustration.  
So, consider that Ref.\,\cite[Sec.\,I]{BaBar:2012bdw} provides a 
representation of pion form factor data fitted on $0.3\leq\sqrt{s}/{\rm GeV}\leq3$.
It is depicted in Fig.\,\ref{F1source} along with data from Refs.\,\cite{Amendolia:1986wj, Pedlar:2005sj, Huber:2008id, BaBar:2012bdw}.
(Figure~\ref{F1source} displays the magnitude-squared of the BaBar function on and beyond its timelike fitting domain.
)
Since we will subsequently work with theory predictions for $\pi$, $K$ form factors on a limited domain of spacelike momenta, we choose 40 points, spaced equally on $Q^2\in [0,4]\,$GeV$^2$, and define our test source form factor by the 
magnitude values of the BaBar fit, $|F_B|$, at these points.  
In proceeding, three things should be borne in mind.
The BaBar fit possesses a branch point at $s=4m_\pi^2$; it is not real at spacelike momenta (this constraint was not imposed); and an absolute value does not define an analytic function.  
So, in using $|F_B|$ to define source input at spacelike momenta, one cannot expect the SPM to return $F_B$ itself.  
Our benchmarking will therefore reveal just what sort of analytic extension one should expect to obtain from real spacelike information. 
\\[1ex]
\textsf{Step 1 -- spacelike input}.
Let $F_B(s)$ be the com\-plex-valued BaBar pion form factor parametrisation; see Eqs.\,(26)-(33) and Table\ VI central parameters in Ref.\,\cite{BaBar:2012bdw}. 
Construct $N=40$ input pairs as follows:
$x_{\max}=4\,{\rm GeV}^2$, $\mathcal D_N=\{(x_i,y_i)\}_{i=0}^{N-1}$, 
$x_i = i x_{\max}/(N-1)$, 
$y_i= |F_B(-x_i+i0)|$.
Working with spacelike momenta, the $\{y_i\}$ are the real, positive magnitude values of the directly continued fit (no phase for $-s=Q^2>0$).
No additional normalisation is applied; the parameters and input ordinates are held fixed; no experimental replicas or fit-parameter resamplings are introduced.

\smallskip

\noindent\textsf{Step 2A -- subset interpolation}.
Choose $M < N/2$.  
Then, in a 
pseudorandom process, select an $M$-point subset of the $N$ available source elements that always includes $x=0$.
There are $\binom{39}{M-1}$ possibile such subsets.

Arrange these $M$ nodes as $x_1=0<x_2<\cdots<x_M$, form the pairs $\{ (u_j = x_j / x_{\max}, h_j = H(x_i))\}_{j=1}^M$, ${\mathcal H}(x) = x |F_B(-x+i 0)|$, then construct the 
Thiele interpolation:
\begin{equation}
 C_M(u)=b_0+\cfrac{u-u_1}{b_1+\cfrac{u-u_2}{b_2+\ddots+\cfrac{u-u_{M-1}}{b_{M-1}}}}, \\
 \label{eq:babar-spm-fraction}
\end{equation}
with coefficients obtained recursively so as to reproduce the $h_j$ values within numerical tolerance. 
$\mathcal H_M(x) = C_M(x/x_{\max})$.
Equation~\eqref{eq:babar-spm-fraction} accommodates $h_1=b_0=0$. 

The reconstructed physical form factor is
\begin{equation}
 R_M(x) \stackrel{x\neq 0}{=} \mathcal H_M(x)/x
 \,, \quad  R_M(0)=\mathcal H_M'(0).
 \label{eq:babar-spm-origin}
\end{equation}
The structural numerator zero at $x=0$ is factored algebraically; no constant is subtracted.  So, the origin anchor fixes $H(0)=0$ but leaves $R_M(0)$ predicted. The functions are not subsequently rescaled to enforce $R_M(0)=1$.

\smallskip

\noindent\textsf{Step 2B -- spacelike acceptance}.
A candidate interpolation is only accepted if it reproduces the selected inputs, has finite physical endpoint values and no genuine real-axis pole on $0\leq x\leq40\,{\rm GeV}^2$, and is continuously differentiable and nonincreasing on the interior of that interval, within numerical tolerance.
The conditions apply to $R_M$, not to $H$. 
\emph{N.B}. No timelike pole or zero location, resonance width, or agreement with timelike data is considered when deciding upon acceptance. 

\smallskip

\noindent\textsf{Step 2C: accepted populations.}
Using $M=4, \ldots, 8$, retain the first $K=5\,000$ Step~2A interpolants that meet the Step~2B acceptance criteria.
Results are reported with $M=7, 8$.  
$M=4,5,6$ were used to validate the $5\,000$ interpolant procedure: all outcomes are consistent within $1\sigma$.
For $M>8$, interpolant construction and selection becomes unnecessarily time consuming.  
Notwithstanding, $M=9,\ldots,20$ were each checked with $500$ interpolants each: additional structure is possible in the resonance region, but there is otherwise no impact.  
N.B.\  $M$-bins are kept separate; and no post-construction pole-family filter is applied to the populations.

\smallskip

\noindent\textsf{Step 3: timelike continuation}.
{\allowdisplaybreaks 
Using the $5\,000$ interpo\-lants, evaluate their rational functions at $x=-s$ and form, at each value of $s$, timelike or spacelike:
\begin{subequations}
 \label{eq:babar-spm-summary}
\begin{align}
{\mathpzc I}_M^K(s) & = \{ k=1,\ldots, K \, | \, G_{M}^k (s) = |R_{M,k}(-s)|^2 \}, \\
 \widetilde G_M(s) & =\operatorname{median}_{k} {\mathpzc I}_{M} (s), \\
 \mathcal B_M(s) & =[q_{0.16}^M(s),q_{0.84}^M(s)] .
\end{align}
\end{subequations}
$ \widetilde G_M(s)$ is the $s$-dependent median value of the interpolant set and one records a $1\sigma$ band around this value.  (The band is not necessarily symmetric about the median.)
}

The results obtained using this procedure are displayed in Fig.\,\ref{F1source}.
Plainly, the spacelike input is reproduced, with $F_\pi(0) = 0.986(4)$ -- recall, we did not constrain $F(0)$.
Regarding the timelike domain, 
the BaBar-fitted hump associated with the $\rho$ resonance, mass $m_\rho = 0.7750(4)\,$GeV and width $\Gamma_\rho = 0.1496(7)\,$GeV, is recovered from $|F_B(Q^2)|$ as a pole, located at $0.760(3)$.
With increasing timelike $s$, the SPM analysis returns a quark-hadron duality smoothed representation of the resonance domain (out to $s \approx 6\, {\rm GeV}^2$)
and accurately recovers the BaBar fit beyond that.
Once again, the BaBar fit was restricted to $0.09 \leq s/{\rm GeV}^2 \leq 9$ and the SPM reconstruction of timelike behaviour was built using only $|F_B(Q^2)|$ spacelike information on $-s = Q^2 \in [0,4]\,$GeV$^2$.
Evidently, there is no significant sensitivity to the $M$ value.



\medskip

\noindent\textit{3.\ Prediction: Timelike Pion Form Factor}\,---\,%
Having shown that, given only spacelike information on $Q^2\in [0,4]\,$GeV$^2$, the SPM returns a robust reconstruction of timelike form factor behaviour, with smoothing of the resonance domain, we can now take any given result for $F_\pi(Q^2)$ and deliver an associated timelike prediction.  

One might like to use results obtained using lattice Schwinger function methods for this purpose.
However, available results \cite{Alexandrou:2021ztx, Ding:2024lfj, QCDSF:2025giv} are insufficiently precise to enable therefrom the development of meaningful timelike predictions.  This is true for both the $\pi$ and $K$.
Consequently, we work instead with predictions obtained using continuum Schwinger function methods.

In Ref.\,\cite{Yao:2024drm}, a symmetry-preserving truncation of the quantum field equations describing hadron properties \cite{Roberts:1994dr} was used to deliver parameter-free predictions for all $\pi$, $K$ elastic electromagnetic form factors and thereby unify them with kindred results for nucleon elastic electromagnetic and gravitational form factors \cite{Yao:2024uej, Yao:2024ixu}.  

\begin{figure*}[t]
\centerline{%
\includegraphics[clip, width=0.98\textwidth]{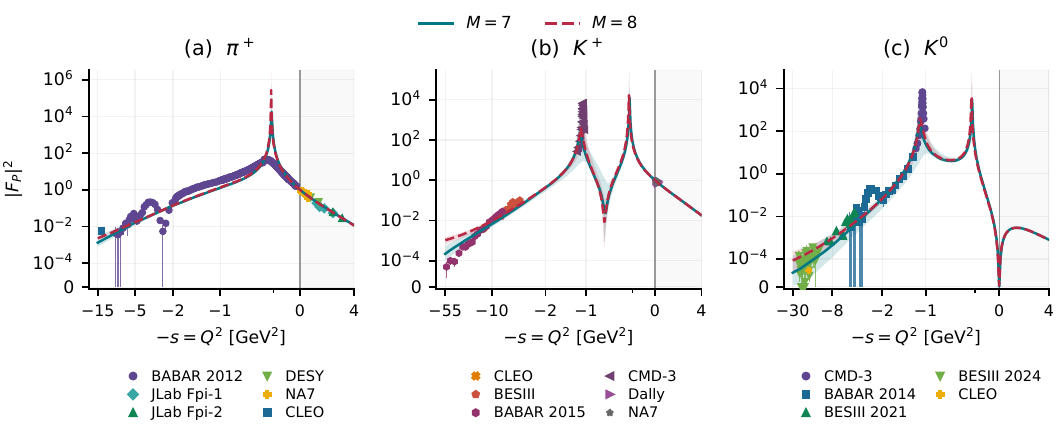}}

\caption{\label{Fig2}
{\sf (a)}
SPM prediction for pion form factor.
%
Data: spacelike \cite{Amendolia:1986wj, Ackermann:1977rp, Brauel:1979zk, Horn:2006tm, Huber:2008id} 
and timelike \cite{Pedlar:2005sj, BaBar:2012bdw}.
In this and the other panels.  
$M=7$  -- solid dark-cyan curve;
$M=8$  -- dashed red curve.
Both are bracketed by the associated 68\% band defined in Eq.\,\eqref{eq:babar-spm-summary}: within mutual uncertainties, the SPM predictions are indistinguishable.
%
{\sf (b)}
SPM prediction for charged kaon form factor.
Data from Refs.\,\cite{Dally:1980dj, Amendolia:1986ui, CLEO:2005tiu, BaBar:2015lgl, Kozyrev:2017agm, BESIII:2018ldc}.
%
{\sf (c)} 
Neutral kaon form factor.
Data from Refs.\,\cite{Seth:2013eaa, BaBar:2014uwz, CMD-3:2016nhy, BESIII:2021yam, BESIII:2023zsk} -- only timelike.
%
%
}
\end{figure*}

The Ref.\,\cite{Yao:2024drm} analysis used algorithms that enabled direct calculation of $F_\pi(Q^2)$ on $Q^2\in [0,3.2]\,$GeV$^2$.  
Explanations for this restriction are provided therein, but they are not pertinent here.  
For us, it is sufficient to know that the pointwise behaviour of $F_\pi(Q^2)$ is available from that study on a material domain of spacelike $Q^2$.  
This being the case, then the method detailed in Sec.\,2 can be applied.
The only alteration is that, in Step~1, we use $N=44$, $x_{\max} = 3.2\,$GeV$^2$, as provided \cite{Yao:2024drm}.

The result, drawn in Fig.\,\ref{Fig2}(a), is a parameter-free prediction at both spacelike and timelike momenta: 
spacelike, because it is simply a set of interpolants that represent the \emph{ab initio} CSM result, which agrees with available precise data \cite{Horn:2006tm, Huber:2008id};
and timelike, because the SPM supplies a practitioner-independent extrapolation of the spacelike result.
The SPM delivers $F_\pi(0) = 1.0004(5)$, \emph{i.e}., charge conservation, without being constrained to do so; and the charge radius is 
$r_\pi = 0.6682^{+0.0007}_{-0.0002}\,$fm, 
reproducing the Ref.\,\cite{Yao:2024drm} prediction.

The SPM continuation locates a pole at  $\sqrt s = 0.727(2)\,$GeV, which is consistent with the character of the CSM truncation used in the Ref.\,\cite{Yao:2024drm}.  In such analyses, the strong-interaction-dressed photon-quark vertex exhibits a simple pole at the mass of the lightest vector meson, interpreted as the $\rho$-meson \cite{Roberts:1994hh, Maris:1999bh}.

As with the BaBar benchmark, but without reference to any information from Ref.\,\cite{Yao:2024drm} that is explicitly associated with timelike momenta, the SPM analysis delivers a prediction for the timelike pion form factor that expresses a quark-hadron duality smoothed representation of the resonance domain (out to $s \approx 6\, {\rm GeV}^2$).
Deeper into the timelike region, the SPM continuation of the Ref.\,\cite{Yao:2024drm} spacelike result agrees better with the Ref.\,\cite[CLOE]{CLEO:2005tiu} measurement than does the BaBar parametrisation, which was fitted on $0.09 \leq s/{\rm GeV}^2 \leq 9$.

\medskip

\noindent\textit{4.\ Prediction: Timelike Kaon Form Factors}\,---\,%
Available CSM analyses of kaons neglect isospin breaking and weak interaction effects, so neutral and charged kaons are degenerate in mass and indistinguishable in structure.  Notwithstanding, their differing electric charges naturally have a big impact on their elastic electromagnetic form factors.
The identical wave functions mean that, in approaching kaon elastic electromagnetic form factors, CSM analyses typically deliver independent predictions for in-kaon $u=d$ (isospin symmetry) and $\bar s$ form factors and then combine them to deliver predictions for comparison with experiment; \emph{e.g}., Ref.\,\cite[Sec.\,III]{Maris:2000sk}:
$F_{K^+} = e_u F_K^{u\gamma u} + e_{\bar s } F_K^{s\gamma s}$ and 
$F_{K^0} = e_d F_K^{u\gamma u} + e_{\bar s } F_K^{s\gamma s}$, $e_u=2/3$, $e_d=-1/3$, $e_{\bar s} = 1/3$.
Today, there are no data on these flavour-separated form factors, so the SPM predictions for charged and neutral kaon form factors are, in a sense, double-blinded: 
the SPM treatment described in Sec.\,2 is applied to CSM predictions for the flavour-separated form factors, for which there is neither spacelike nor timelike data, then the independent results are combined to produce form factors for the observed states, which may subsequently be compared with real data. 

Against this backdrop, we proceed as explained in Sec.\,2: 
from Ref.\,\cite{Yao:2024drm}, extract $N=52$ nodes on $Q^2\in [0, 4]\,$GeV$^2$ for in-kaon $u$, $\bar s$ form factors; 
then proceed with Steps~2 and 3 from this starting point, obtaining SPM predictions for physical charged and neutral kaons by combining the flavour-separated results.
Since the $u$-in-$K$ form factor involves the strong-interaction-dressed photon--$u$-quark vertex and $\bar s$-in-$K$, the analogous photon--$s$-quark vertex, the SPM reconstructions of the physical meson combinations should exhibit two poles, one at $m_\rho$ and another at the $\phi$-meson mass, $m_\phi$.

\smallskip

\noindent\underline{Charged kaon}.\ The SPM prediction for the $K^\pm$ form factor is displayed in Fig.\,\ref{Fig2}(b) and compared with data \cite{Dally:1980dj, Amendolia:1986ui, CLEO:2005tiu, BaBar:2015lgl, Kozyrev:2017agm, BESIII:2018ldc}.
Regarding the SPM result, charge conservation is exact: $|F_{K^\pm}(0)| = 1.0001(8)$; 
and the charge radius 
$r_{K^\pm} = 0.6056^{+0.0036}_{-0.0011}\,$fm, 
matching Ref.\,\cite{Yao:2024drm}.

Into the timelike region, the SPM results exhibit poles at 
$\sqrt s = 0.736(3), 1.037(2)\,$GeV, locations consistent with those of the input study \cite{Yao:2024drm}.  
Thus, this independent SPM kaon analysis delivers an estimate of $m_\rho$ in near agreement with that of the in-pion $u$-quark analysis, thereby reproducing the Ref.\,\cite{Yao:2024drm} result that the $u$-in-$\pi$ and $u$-in-$K$ charge distributions are almost identical.

With $s$ increasing through the resonance region, the SPM again delivers a timelike charged-kaon form factor that expresses a duality-smoothed representation of the data \cite{CLEO:2005tiu, BaBar:2015lgl, Kozyrev:2017agm, BESIII:2018ldc}.
Beyond the resonance region, the SPM predictions agree with all data on their common domain of coverage \cite{CLEO:2005tiu, BaBar:2015lgl, BESIII:2018ldc}. 
Only Ref.\,\cite[BaBar]{BaBar:2015lgl} reports results on $s \gtrsim 15\,$GeV$^2$; and on this domain, the SPM predictions lie above that data.  
This raises a question that might be worth addressing with new data, at least so as to inform future theory developments.

For this charged-kaon case, it is worth stressing that the uncertainty bands associated with the $M=7, 8$ SPM timelike continuations  are independent, they overlap out to $s \approx 40\,$GeV$^2$ and are within $\approx \sqrt 2 \sigma$ beyond that border.  So, statistically, there is no tension between them. 

\smallskip

\noindent\underline{Neutral kaon}.\ 
The $K^0$ electromagnetic form factor is the most stringent test of the CSM results in Ref.\,\cite{Yao:2024drm}: there is no data on the spacelke domain, upon which the prediction therein was delivered and from which we take the input, yet ample comparison data on the timelike domain \cite{Seth:2013eaa, BaBar:2014uwz, CMD-3:2016nhy, BESIII:2021yam, BESIII:2023zsk}.
%
Working with the spacelike behaviour of the result in Ref.\,\cite{Yao:2024drm}, the SPM delivers the prediction for the neutral kaon form factor displayed in Fig.\,\ref{Fig2}(c).
Charge conservation is exact: $F_{K^0}(0) = 0.00085(86)$; and 
$r_{K^0}^2 = - (0.2656^{+0.0015}_{-0.0056}\,{\rm fm})^2$, 
matching experiment \cite{ParticleDataGroup:2026mpi} and correcting Ref.\,\cite{Yao:2024drm}.
The relative hardness of the $\bar s$-in-$K^0$ form factor explains the negative charge-radius-squared.
At smaller timelike momenta, the $K^0$ SPM predictions exhibit the same poles as the $K^\pm$ results.  

\begin{figure}[t]
\centerline{%
\includegraphics[clip, width=0.44\textwidth]{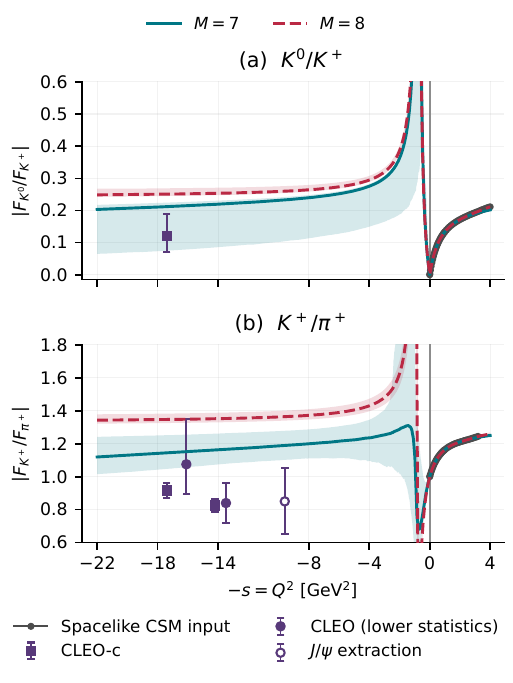}}
\vspace*{-2ex}

\caption{\label{F3source}
SPM predictions and available data on the ratios 
$|F_{K^0}|/|F_{K^+}|$ \cite{Seth:2013eaa} 
and 
$|F_{K^+}|/|F_{\pi}|$ \cite{CLEO:2005tiu, Seth:2007hw, Seth:2012nn}.
$M=7$ SPM result -- solid dark-cyan curve;
$M=8$ -- dashed red.
Both are bracketed by the associated 68\% band defined in Eq.\,\eqref{eq:babar-spm-summary}.
}
\end{figure}

Once more, with $s$ increasing through the resonance region, the SPM analysis delivers a timelike neutral-kaon form factor that can be seen as a duality averaged representation of the data \cite{BaBar:2014uwz, CMD-3:2016nhy, BESIII:2021yam}.
Beyond the resonance region, the SPM predictions agree with all available data \cite{Seth:2013eaa, BaBar:2014uwz, CMD-3:2016nhy, BESIII:2021yam, BESIII:2023zsk}.  
Recall that none of this data played any role in developing the SPM continuation of the Ref.\,\cite{Yao:2024drm} prediction on $F_{K^0}(Q^2>0)$.  

\smallskip


\noindent\underline{SU$(3)$ flavour asymmetry}.\ 
At $s\approx 20\,$GeV$^2$, the SPM analysis predicts 
$|F_{K^0}|/|F_{K^+}| = 0.227^{+0.011}_{-0.096}$, in agreement with the available measurement \cite{Seth:2013eaa}; see Fig.\,\ref{F3source}(a).
The ratio diminishes with increasing $s$ because, for $|s|\gg 1\,$GeV, the $\bar s$-in-$K$ and $d$-in-$K$ form factors become identical: to hard probes, spacelike or timelike, differences between $u=d$ and $s$ quarks are invisible.

A useful measure of Higgs-boson impacts on pseudoscalar meson structure is the leptonic decay constant ratio \cite{ParticleDataGroup:2026mpi}: $f_K/f_\pi \approx 1.2$.  
In pQCD, one finds that, for $|s| \gg 1\,$GeV$^2$,  $|F_{K^+}|/|F_{\pi}| \approx f_K^2/f_\pi^2 \approx 1.42$ \cite{Lepage:1979zb, Efremov:1979qk, Lepage:1980fj}.
The SPM prediction is $|F_{K^+}|/|F_{\pi}| = 1.25^{+0.055}_{-0.051}$, \emph{viz}.\ roughly $3\sigma$ below the far-asymptotic pQCD result.  
On the other hand, if one evaluates the leading-order (LO) pQCD formula using modern estimates of the $K$, $\pi$ distribution amplitudes (DAs) that are appropriate to the experiment scale \cite{Roberts:2021nhw}, then the ratio is $1.31(10)$ \cite{Yao:2024drm}, in accord with the SPM prediction. 
However, the data in Fig.\,\ref{F3source}(b) lie well below the SPM prediction: there is a $ \lesssim 7\sigma$ disagreement.
This deserves to be revisited by experiment.

Turning away from the ratio and considering the form factors themselves, one finds that with realistic $K$, $\pi$ DAs, the pQCD formula yields $|F_{K^+}| = 0.014(1)$, $|F_{\pi}| = 0.011(1)$ \cite{Yao:2024drm}.  
In contrast, the SPM predictions are 
$|F_{K^+}| =0.067^{+0.006}_{-0.007}$\,,
$|F_{\pi}| = 0.048^{+0.003}_{-0.001}$\,,
\emph{i.e.}, $4.5^{+0.4}_{-0.3}$-times larger.
Evidently, whilst the ratio matches the pQCD expectation, the form factor values themselves do not.
Hence, especially because QCD scale evolution is logarithmic, one should expect that very large values of $|s|$ are required before LO pQCD results supply a good approximation to hadron elastic form factors themselves. 

\medskip

\noindent\textit{5.\ Summary and Perspective}\,---\,%
Working with results for $\pi$, $K$ elastic electromagnetic form factors, obtained on a limited domain of spacelike momentum transfer squared, $Q^2>0$, via a systematically improvable truncation of QCD's continuum quantum field equations of motion, we present parameter-free predictions for the behaviour of these form factors at timelike momenta.
The predictions cover the entire domain that has thus far been explored in experiments ($0 \leq s \lesssim 50\,$GeV$^2$) and  deliver a favourable comparison with available data.  
Importantly, none of that data was used to inform/constrain the analysis.
Our study indicates that quark-hadron duality is a reliable tool for practically all timelike momenta, \emph{viz}.\ the calculation of form factors using gluon + quark degrees of freedom delivers timelike form factors that behave as smoothed representations of data through the resonance region and agree with data beyond.

The objective 
character of the analysis, which is based exclusively upon analytic function theory, argues strongly for consistency between available spacelike and timelike data.  
Therefore, it validates existing $Q^2>0$ form factor results obtained using Sullivan process experiments.
Furthermore, it suggests that existing timelike data may be used to anticipate, or even predict, the outcome of future measurements at larger spacelike $Q^2$.

It is worth stressing that the method proposed herein is general.  
We developed predictions for timelike form factors by employing results obtained using continuum Schwinger function methods.  
However, if/when a new source of (arguably more robust and/or extensive) spacelike information becomes available, then the method can be employed, without change, using the new source.

Extension of this analysis to nucleon elastic electromagnetic (and gravitational) form factors is desirable. 
Spacelike predictions are available \cite{Yao:2024uej} and spacelike and timelike data exist -- \emph{e.g}., Refs.\,\cite{Punjabi:2015bba, Wojtsekhowski:2026zxn, BaBar:2013ves, BESIII:2015axk, BESIII:2021rqk}; so, meaningful, informative comparisons may be anticipated.



\medskip

\noindent\textit{Acknowledgments}\,---\,%
We thank ECT* for hosting the Workshop ``Theoretical Motivations and Empirical Evidence for Diquark Correlations in Hadrons'', during which this analysis was first made public and acknowledge interactions with the participants, including M.\ Ding, G.\ Eichmann, X.-P.\ Li, J.\ Rodr\'iguez-Quintero, Z.-N.\ Xu, and Z.-Q.\ Yao.
Work supported by
National Natural Science Foundation of China, grant no.\ 12135007.


\end{document}